\documentclass[conference]{IEEEtran}
\usepackage{cite}
\usepackage{amsmath,amssymb,amsfonts}
\usepackage{graphicx}
\usepackage{url}
\usepackage{textcomp}
\usepackage{xcolor}
\usepackage{multirow}
\usepackage{booktabs}
\usepackage{tabularx}
\usepackage{hyperref}
\makeatletter

\def\ps@IEEEtitlepagestyle{%
    \def\@oddfoot{%
        \raisebox{25pt}[0pt][0pt]{%
            \begin{minipage}[t]{\columnwidth}
                \footnotesize
                \rule{0.35\columnwidth}{0.4pt}\\[3pt]
                \textdagger\ These authors contributed equally to this work\\
                * Corresponding Author

                \vspace{12pt}

                979-8-3195-2754-7/26/\$31.00 \copyright~2026 IEEE
            \end{minipage}%
        }%
    }%
    \def\@evenfoot{}%
}

\makeatother
\begin{document}

	\title{Noise Effects on CNN, Transformer, and MambaOut Architectures in Brain MRI Classification }
	
	\author{
		\IEEEauthorblockN{Mohammad Hosseini\textsuperscript{\textdagger}}
		\IEEEauthorblockA{\textit{Department of Computer Engineering}\\
			\textit{Faculty of Engineering}\\
			\textit{University of Ilam }\\
			Ilam, Iran \\
			40013119812@ilam.ac.ir}
		\and
		\IEEEauthorblockN{Seyed Hossein Hosseini DolatAbadi\textsuperscript{\textdagger,*}}
		\IEEEauthorblockA{\textit{Department of Artificial Intelligence}\\
			\textit{Faculty of Computer Engineering}\\
			\textit{University of Isfahan}\\
			Isfahan, Iran \\
			S.H.Hosseini@mehr.ui.ac.ir}
		\and
		\IEEEauthorblockN{Ahmad Reza Naghsh-Nilchi\textsuperscript{\textdagger}}
		\IEEEauthorblockA{\textit{Department of Artificial Intelligence}\\
			\textit{Faculty of Computer Engineering}\\
			\textit{University of Isfahan}\\
			Isfahan, Iran \\
			nilchi@eng.ui.ac.ir}
	}
	
	\IEEEaftertitletext{\vspace{-0.5\baselineskip}}
	
	\maketitle
	
	\begin{abstract}
		A key aspect of computer-aided diagnosis is the classification of brain tumors based on magnetic resonance imaging (MRI); however, the presence of noise in the images can cause deep learning models---despite their high accuracy---to experience a significant drop in performance. In this study, a systematic analysis for the multi-class classification of brain tumors was conducted using the BDNeuro-MRI dataset, evaluating four deep learning architectures: ResNet50, DenseNet161, Swin Transformer-Tiny (Swin-T), and MambaOut-Tiny. The results indicated that on noise-free images, all models performed comparably (accuracy 95.84--97.98\%), with ResNet50 reaching the highest accuracy of 97.98\%. In contrast, Swin-T demonstrated markedly lower degradation under noise; specifically, at $\sigma=0.05$, its accuracy dropped to 95.05\% and 95.16\% in the presence of Gaussian and Rician noise, respectively. Even at the highest noise level examined ($\sigma=0.20$), Swin-T maintained accuracies of 61.75\% and 53.77\%, whereas the performance of ResNet50 and DenseNet161 fell to approximately 13\%. These results demonstrate that high accuracy on noise-free MRI images does not necessarily imply adequate model robustness against noise, highlighting the importance of evaluating performance under noisy conditions. Overall, Swin-T and MambaOut-Tiny degraded considerably less than the conventional CNN models under noise, although none of the models remained reliable at the highest noise level.

	\end{abstract}
	
	
	\section{Introduction}
	Brain tumor diagnosis remains challenging because MRI-based assessment involves multiple tasks, including tumor detection, segmentation, and classification, while manually evaluating the large number of images generated in clinical practice is difficult. Accurate classification of brain tumor types is important for treatment planning and clinical decision-making \cite{ref1}. Magnetic Resonance Imaging (MRI) is widely used for brain tumor assessment because it provides detailed soft-tissue contrast and anatomical information without the use of ionizing radiation \cite{ref2}.
	
	The development of AI-based diagnostic systems has expanded alongside the increased availability of medical data. This advancement—specifically through the use of deep learning methods—eliminates the need for manual feature engineering, enabling the automatic learning of distinctive features from medical images \cite{ref3}. Convolutional Neural Networks (CNNs) have been widely employed for medical image classification. The ResNet architecture facilitated the training of deep networks by introducing the concept of residual learning \cite{ref4}, whereas DenseNet improved feature propagation and reuse through dense connections \cite{ref5}. However, these architectures are limited in their ability to model long-range spatial dependencies.
	
	Transformer-based architectures can serve as an alternative approach for learning visual representations. The Vision Transformer (ViT) demonstrated that the self-attention mechanism can model relationships between different image regions and extract global image representations \cite{ref6}. Similarly, the Swin Transformer introduced hierarchical representations and a shifted-window-based attention mechanism, offering an efficient method for modeling spatial relationships across various scales \cite{ref7}. Consequently, the use of these Transformer-based architectures in medical imaging has recently garnered significant attention, as both local information and global contextual relationships within the image can be crucial \cite{ref8}. Another recent architecture is MambaOut, which removes the state-space token mixer of Mamba and relies on gated convolutional blocks within a hierarchical design \cite{ref9}.
	
	Although deep learning models demonstrate high accuracy in classifying noise-free medical images, their performance in real-world scenarios does not necessarily reflect their reliability. MRI images can be affected by noise during acquisition and reconstruction, and such alterations can modify the image's distinguishing features. In this study, Gaussian noise is used to simulate various types of noise; however, Rician noise is of greater significance for MRI images due to their specific characteristics \cite{ref10}. It can be concluded that the strong performance of models on noise-free images does not imply they will perform equally well on noisy images; consequently, evaluating model performance in the presence of noise and image variations is crucial for assessing robustness and reliability.
	
	Accordingly, this study presents a systematic comparison of four architectures, namely ResNet50, DenseNet161, Swin Transformer-Tiny (Swin-T), and MambaOut-Tiny, for multiclass brain tumor classification using the BDNeuro-MRI dataset (Version 7)\cite{ref11}. Rather than evaluating the models only on clean images, their behavior is investigated under multiple levels of Gaussian and Rician noise applied to the test set. All models are evaluated under identical experimental conditions to provide
    a consistent and fair architectural comparison. To ensure reproducibility, the complete implementation is made publicly available.\footnote{Source code, training configuration, and noise-generation scripts:\\ 
    \url{https://github.com/Mohamad-Hosseini/Noise-Robust-Brain-MRI}.}

	The remainder of this paper is organized as follows: Section II reviews the related literature on deep learning for brain tumor classification. Section III describes the materials, including the dataset, and the experimental methodology. Section IV presents the results of our robustness evaluations and provides a comprehensive discussion. Finally, Section V concludes the study and outlines potential directions for future research.
	
	\section{Related Works}
	Numerous deep learning methods have been employed for the automated classification of brain tumors using magnetic resonance imaging (MRI) scans. Early research focused on Convolutional Neural Networks (CNNs) due to their high capability in extracting local and discriminative features from medical images. By learning hierarchical representations directly from MRI scans, CNN-based models have achieved promising results in brain tumor classification \cite{ref12,ref13,ref14}. However, their ability to capture relationships between spatially distant regions and the global information present in complex medical images remains limited \cite{ref15}.
	
	In recent years, Transformer-based architectures have garnered increasing attention in the field of medical image analysis, largely due to the self-attention mechanism. Notably, the Vision Transformer (ViT)—by partitioning images into smaller segments known as patches—enables the learning of relationships between distant image regions and has demonstrated promising performance in brain tumor classification tasks \cite{ref16,ref17}. Another significant example is the Swin Transformer; utilizing hierarchical feature representations and a shifted-window attention mechanism, it can efficiently extract and comprehend both local and global image information \cite{ref18}.
	
	Several studies have investigated the application of transformer models for brain tumor MRI classification. Transformer-based methods have shown strong capability in learning global anatomical patterns, while CNN-based models remain effective in extracting local texture features \cite{ref19}. Hybrid CNN-transformer approaches have also been explored to combine local and global feature extraction capabilities for improved tumor classification performance \cite{ref20}.
	
	Although many existing studies report high classification accuracy, most evaluations are performed under clean imaging conditions. In real clinical environments, MRI images may contain acquisition noise and quality degradation that can negatively affect model reliability. Gaussian noise in the complex-valued MRI signal leads to a Rician distribution in magnitude MR images, which is an important characteristic of noise in MRI data \cite{ref21}. Therefore, robustness evaluation under noisy conditions is essential for developing reliable deep learning-based CAD systems.

	Unlike typical studies that primarily focus on classification accuracy using noise-free images, this research presents a controlled comparison of various models—including ResNet50, DenseNet161, Swin Transformer-Tiny (Swin-T), and MambaOut-Tiny—to evaluate their robustness against varying levels of Gaussian and Rician noise and assess their performance under conditions of image degradation and noise.
	
	\section{Materials and Methods}
	
	\subsection{Dataset}
	The BDNeuro-MRI dataset \cite{ref11} (version 7) was used for training and evaluating the models. This dataset comprises four classes—Glioma, Meningioma, Pituitary Tumor, and No Tumor—and contains 5,941 T1-weighted, contrast-enhanced brain MRI images. To ensure a fair comparison among the architectures, the dataset was divided into training, validation, and test sets, with verification confirming no image overlap between these subsets. Furthermore, all models were trained using identical preprocessing and data augmentation methods. A detailed summary of the dataset characteristics, data partitioning, input dimensions, and preprocessing steps is presented in Table I.
	
	\begin{table}[htbp]
		\caption{Dataset characteristics and data preparation pipeline for the BDNeuro-MRI dataset.}
		\label{tab:bdneuro_mri_dataset}
		\centering
		\small
		\begin{tabularx}{\linewidth}{>{\bfseries}l X}
			\toprule
			Feature & Description \\
			\midrule
			Dataset & BDNeuro-MRI, Version 7 \\
			\cmidrule(r){1-2}
			Total Images & 5,941 T1-weighted contrast-enhanced brain MRI images \\
			\cmidrule(r){1-2}
			Classes & Glioma, Meningioma, Pituitary Tumor, and No Tumor \\
			\cmidrule(r){1-2}
			Data Split & 70\% Training (4,160) $\mid$ 15\% Validation (892) $\mid$ 15\% Testing (889) \\
			\cmidrule(r){1-2}
			Input Dimensions & $224 \times 224$ pixels \\
			\cmidrule(r){1-2}
			Training Preprocessing & Random rotation ($\pm10^{\circ}$), limited affine transformations, and ImageNet normalization \\
			\cmidrule(r){1-2}
			Val/Test Preprocessing & Resizing to $224 \times 224$ pixels, tensor conversion, and ImageNet normalization (no augmentation) \\
			\bottomrule
		\end{tabularx}
	\end{table}
	
	\subsection{Training Strategy and Hyperparameters}
	The models employed in this study were initialized using weights pre-trained on the ImageNet dataset and trained under identical experimental conditions. Table II summarizes the key training configurations. The training process was conducted in two stages: initially, the classification layer was trained while the network backbone remained frozen; subsequently, the entire network underwent fine-tuning to enhance performance. To address class imbalance, a class-weighted and balanced cross-entropy loss function was utilized in conjunction with label smoothing. Additionally, during the second training stage, the learning rate was gradually reduced using the Cosine Annealing method.
	
	\begin{table}[htbp]
		\caption{Training configuration used for all models}
		\begin{center}
			\begin{tabular}{|l|l|}
				\hline
				\textbf{Parameter} & \textbf{Setting} \\
				\hline
				Optimizer & AdamW \\
				Batch Size & 32 \\
				Phase 1 & Frozen backbone, 5 epochs \\
				Phase 1 Learning Rate & $1\times10^{-4}$ \\
				Phase 2 & Full fine-tuning, 30 epochs \\
				Phase 2 Initial LR & $1\times10^{-5}$ \\
				Weight Decay & $1\times10^{-5}$ \\
				Loss Function & Weighted Cross-Entropy \\
				Label Smoothing & 0.1 \\
				Learning-rate Scheduler & Cosine Annealing \\
				Total Epochs & 35 \\
				Random Seed & 42 \\
				\hline
			\end{tabular}
		\end{center}
	\end{table}
	
	\subsection{Evaluation Criteria}
	Model performance was evaluated using Accuracy, Precision, Recall, Macro-F1, and Balanced Accuracy. Accuracy measures the proportion of correctly classified samples:
	\begin{equation}
		Accuracy=\frac{TP+TN}{TP+TN+FP+FN}
	\end{equation}
	
	Precision and Recall were calculated as:
	\begin{equation}
		Precision=\frac{TP}{TP+FP}
	\end{equation}
	\begin{equation}
		Recall=\frac{TP}{TP+FN}
	\end{equation}
	
	For multi-class evaluation, the F1-score was calculated for each class and then averaged using the macro average:
	\begin{equation}
		F1=\frac{2\times Precision\times Recall}{Precision+Recall}
	\end{equation}
	\begin{equation}
		Macro\text{-}F1=\frac{1}{C}\sum_{c=1}^{C}F1_c
	\end{equation}
	where $C$ denotes the number of classes.
	
	\subsection{Robustness Evaluation Under Noise}
	To evaluate model robustness, controlled Gaussian and Rician noise were injected into the test images before normalization. Gaussian noise was modeled as:
	\begin{equation}
		I_n=I+N(0,\sigma^2)
	\end{equation}
	where $I$ and $I_n$ represent the original and noisy images, respectively, and $\sigma$ controls the noise intensity. Rician noise was generated according to:
	\begin{equation}
		I_n=\sqrt{(I+n_1)^2+n_2^2}
	\end{equation}
	where $n_1$ and $n_2$ are independent Gaussian noise components with standard deviation $\sigma$. Four noise levels, $\sigma\in\{0.05, 0.10, 0.15, 0.20\}$, were evaluated for both noise types.
	
	To quantify the effect of noise, Performance Drop (PD) and Accuracy Retention (AR) were defined as:
	\begin{equation}
		PD=Accuracy_{clean}-Accuracy_{noise}
	\end{equation}
	\begin{equation}
		AR=\frac{Accuracy_{noise}}{Accuracy_{clean}}\times100
	\end{equation}
	These measures provide complementary information on the absolute performance degradation and the proportion of clean-image accuracy retained under noisy conditions.
	
	\section{Results and Discussion}
	
	\subsection{Clean-Test Classification Performance}
	
	Table III presents the classification results on the noise-free test set. To ensure a fair comparison, the experiments were conducted using relatively similar parameter counts and identical training conditions across all four architectures. All four models achieved an accuracy exceeding 95\%. ResNet50 obtained the highest accuracy (97.98\%) and Macro-F1 (97.84\%), while Swin-T recorded the highest balanced accuracy (98.18\%); the differences among the top three models are within one percentage point (about 2--9 test images) and should not be considered statistically significant given the single training run. Overall, all four architectures exhibited high performance in classifying the four brain tumor categories under noise-free conditions.

	\begin{table}[htbp]
		\caption{Classification performance on the clean test set.}
		\label{tab:clean_performance}
		\begin{center}
			% این دستور جدول را دقیقاً به اندازه عرض یک ستون تنظیم می‌کند
			\resizebox{\columnwidth}{!}{%
				\begin{tabular}{|l|c|c|c|c|c|c|}
					\hline
					\textbf{Model} & \textbf{Params (M)} & \textbf{Acc} & \textbf{Macro-F1} & \textbf{Prec} & \textbf{Recall} & \textbf{Bal. Acc} \\
					\hline
					DenseNet161 & 28.7 & 95.84 & 95.84 & 95.33 & 96.42 & 96.42 \\
					ResNet50 & 25.6 & 97.98 & 97.84 & 97.64 & 98.05 & 98.05 \\
					Swin-T & 28.3 & 97.75 & 97.82 & 97.49 & 98.18 & 98.18 \\
					MambaOut-Tiny & 26.5 & 97.08 & 96.99 & 96.59 & 97.44 & 97.44 \\
					\hline
				\end{tabular}%
			}
		\end{center}
	\end{table}

	Figure 1 displays the training and validation learning curves, including accuracy and loss. Stable and consistent convergence is observed across all models during the fine-tuning process; this is evidenced by the gradual stabilization of validation accuracy and the reduction of error without significant signs of overfitting, indicating good generalization capabilities. Notably, the final validation accuracy reached 97.65\% for the Swin Transformer, while ResNet50 and MambaOut-Tiny consistently maintained accuracy levels above 97\%. Figure 2 presents the confusion matrices for the noise-free test set, enabling an assessment of the models' final performance at the class level.
	
	\begin{figure}[htbp]
		\centerline{\includegraphics[width=\columnwidth]{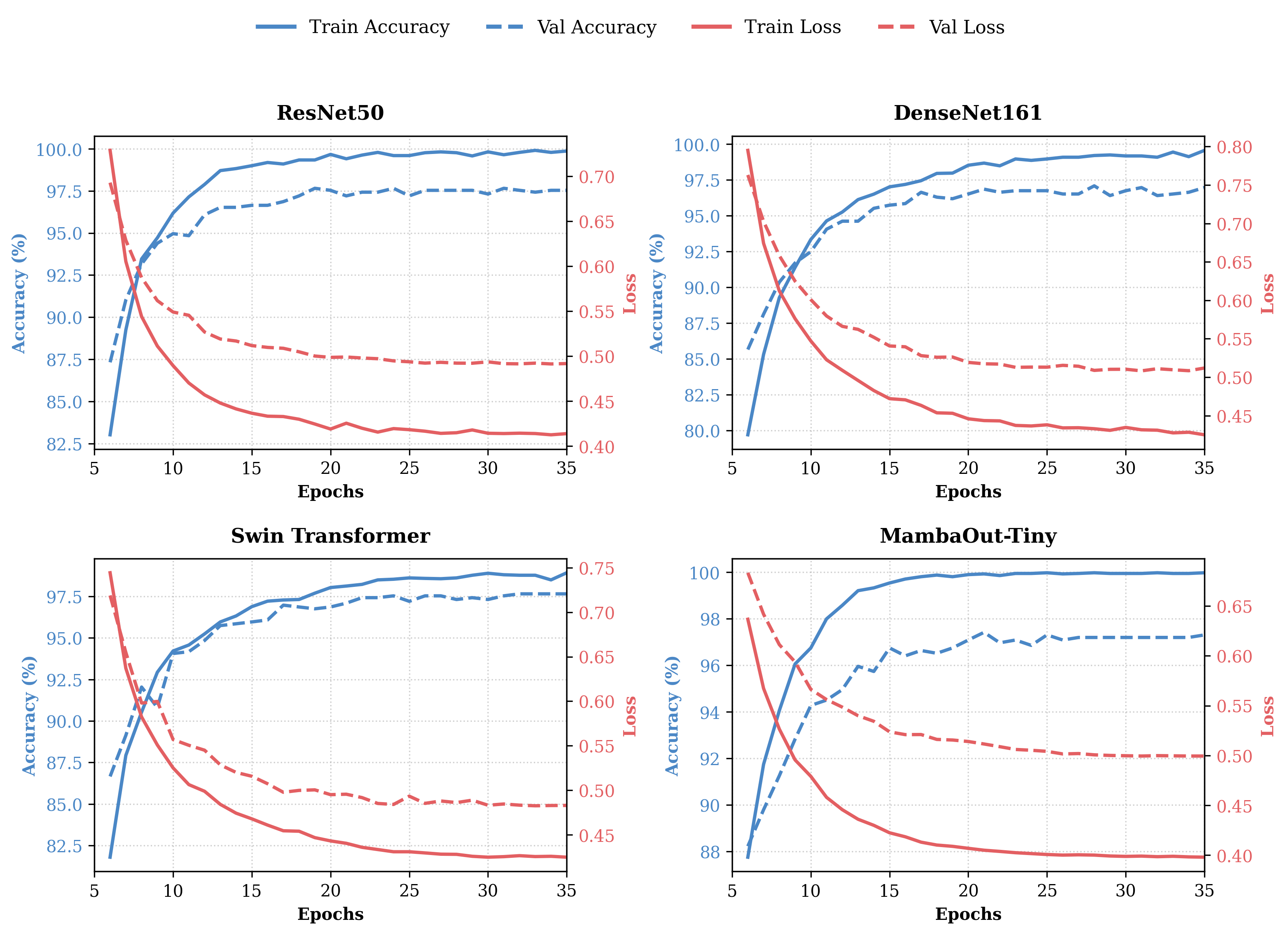}}
		\caption{Training and validation accuracy and loss curves for the four evaluated architectures.}
		\label{fig1}
	\end{figure}
	
	\begin{figure}[htbp]
		\centerline{\includegraphics[width=\columnwidth]{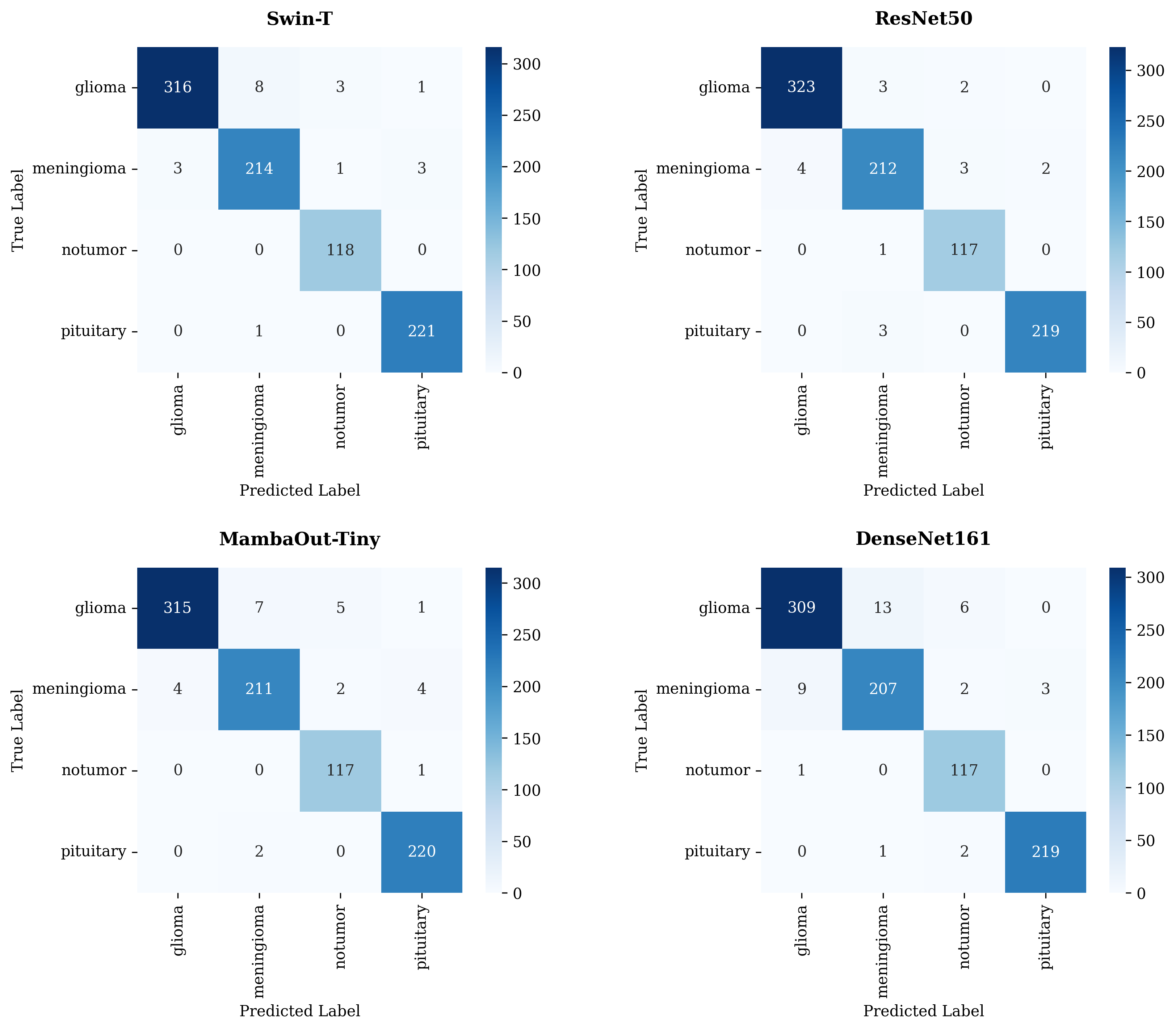}}
		\caption{Confusion matrices of the four models on the clean test set.}
		\label{fig2}
	\end{figure}
	
	The results indicate that all four architectures exhibit high accuracy and similar discriminative capabilities under noise-free conditions. Therefore, high accuracy on the noise-free test set is not a sufficient criterion for comparing the models' behavior—specifically regarding robustness and reliability—in the presence of noise.
	
	\subsection{Robustness under Gaussian and Rician Noise}
	
	Tests involving Gaussian and Rician noise at four different intensity levels were conducted to evaluate the robustness of the models. The evaluations encompassed metrics such as Accuracy, Macro-F1, Precision, Recall, Balanced Accuracy, Performance Degradation (PD), and Accuracy Retention (AR). The general trend of Accuracy is illustrated in Figures 3 and 4, while the precise metric values are summarized in Table IV.
	
	\begin{figure}[htbp]
		\centerline{\includegraphics[width=\columnwidth]{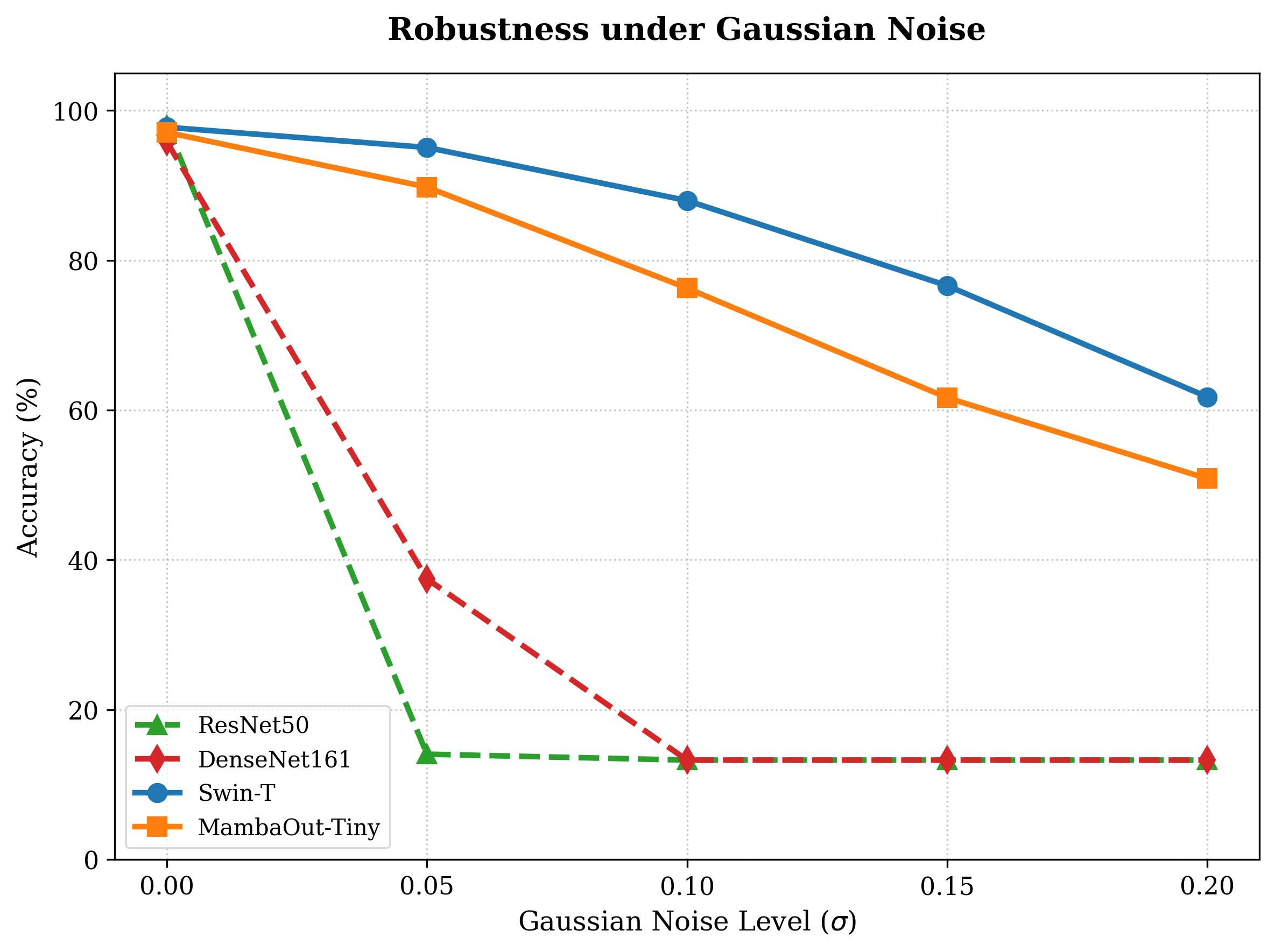}}
		\caption{Accuracy of the four models under increasing Gaussian noise levels.}
		\label{fig3}
	\end{figure}
	
	\begin{figure}[htbp]
		\centerline{\includegraphics[width=\columnwidth]{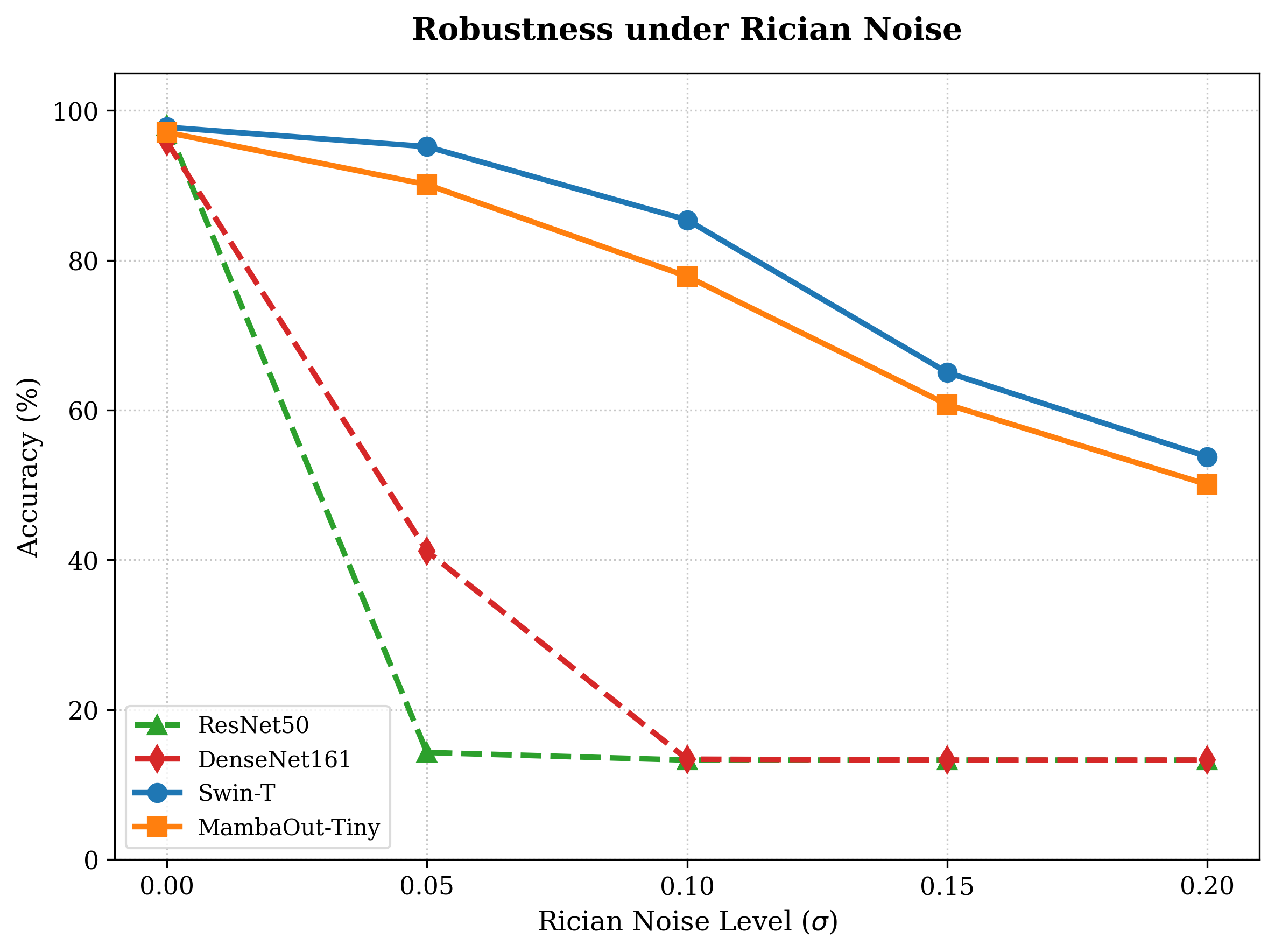}}
		\caption{Accuracy of the four models under increasing Rician noise levels.}
		\label{fig4}
	\end{figure}

	\begin{table*}[htbp]
		\caption{Summary of robustness performance under Gaussian and Rician noise.}
		\begin{center}
			\begin{tabular}{|l|c|c|c|c|c|c|c|c|c|}
				\hline
				\textbf{Model} & \textbf{Noise} & $\sigma$ & \textbf{Acc.} & \textbf{Macro-F1} & \textbf{Precision} & \textbf{Recall} & \textbf{Bal. Acc.} & \textbf{PD} & \textbf{AR} \\
				\hline
				ResNet50 & Gaussian & 0.05--0.20 & 14.06--13.27 & 7.43--5.86 & 15.04--3.32 & 25.79--25.00 & 25.79--25.00 & 83.91--84.70 & 14.35--13.55 \\
				DenseNet161 & Gaussian & 0.05--0.20 & 37.46--13.27 & 34.69--5.86 & 71.33--3.32 & 43.46--25.00 & 43.46--25.00 & 58.38--82.56 & 39.08--13.85 \\
				Swin-T & Gaussian & 0.05--0.20 & \textbf{95.05--61.75} & \textbf{95.07--60.08} & \textbf{95.54--77.40} & \textbf{94.71--58.66} & \textbf{94.71--58.66} & \textbf{2.70--36.00} & \textbf{97.24--63.18} \\
				MambaOut-Tiny & Gaussian & 0.05--0.20 & \textbf{89.76--50.84} & \textbf{88.75--41.15} & \textbf{88.69--68.04} & \textbf{90.49--50.62} & \textbf{90.49--50.62} & \textbf{7.31--46.23} & \textbf{92.47--52.38} \\
				\hline
				ResNet50 & Rician & 0.05--0.20 & 14.29--13.27 & 7.48--5.86 & 53.35--3.32 & 25.80--25.00 & 25.80--25.00 & 83.69--84.70 & 14.58--13.55 \\
				DenseNet161 & Rician & 0.05--0.20 & 41.17--13.27 & 37.01--5.86 & 70.91--3.32 & 46.19--25.00 & 46.19--25.00 & 54.67--82.56 & 42.96--13.85 \\
				Swin-T & Rician & 0.05--0.20 & \textbf{95.16--53.77} & \textbf{95.14--47.22} & \textbf{95.32--71.64} & \textbf{95.04--50.33} & \textbf{95.04--50.33} & \textbf{2.59--43.98} & \textbf{97.35--55.01} \\
				MambaOut-Tiny & Rician & 0.05--0.20 & \textbf{90.10--50.06} & \textbf{89.34--38.80} & \textbf{89.35--66.27} & \textbf{90.56--48.22} & \textbf{90.56--48.22} & \textbf{6.97--47.02} & \textbf{92.82--51.56} \\
				\hline
			\end{tabular}
		\end{center}
	\end{table*}
	
	Under Gaussian noise conditions, the more advanced Swin-T and MambaOut-Tiny architectures exhibited a continuous decline in performance as noise intensity increased. The accuracy of the Swin-T model dropped from 95.05\% at $\sigma=0.05$ to 61.75\% at $\sigma=0.20$, while the accuracy of MambaOut-Tiny fell from 89.76\% to 50.84\%. In contrast, the performance of DenseNet161 rapidly declined to 37.46\% at just $\sigma=0.05$, eventually reaching 13.27\% at $\sigma=0.20$. ResNet50 demonstrated even greater vulnerability, dropping to 14.06\% at $\sigma=0.05$ and remaining around 13.27\% at higher intensities. This drastic degradation of the CNN models under Gaussian noise reflects a severe loss of class discriminability. In fact, the balanced accuracy of 25.00\% indicates that both models collapsed to predicting a single class, so their accuracy (13.27\%) simply equals the prevalence of that class in the test set.
	
	Rician noise bears a closer resemblance to the actual noise encountered in MRI acquisition, yielding similar pattern results. At the highest noise level ($\sigma=0.20$), the Swin-T and MambaOut-Tiny models achieved accuracy rates of 53.77\% and 50.06\%, respectively. In contrast, DenseNet161 and ResNet50 suffered a rapid decline in performance, remaining at 13.27\% for higher noise values, which again corresponds to collapse to a single class.
	
	The metrics of Accuracy Retention (AR) and Performance Drop (PD) also reveal a significant difference between the architectures. Under Gaussian noise with $\sigma=0.20$, the AR values for the Swin-T and MambaOut-Tiny models were 63.18\% and 52.38\%, respectively. Similarly, under Rician noise at the same level, these two models retained 55.01\% and 51.56\% of their initial performance, respectively. In contrast, CNN-based models experienced severe performance degradation in the presence of both types of noise, recording PD values exceeding 82\% (such as 84.70\% for ResNet50).
	
	Overall, our research demonstrates that the primary distinction between the examined architectures lies not merely in their ability to classify noise-free images, but also in their response to image degradation. The Swin-T and MambaOut-Tiny models retained considerably higher accuracy across the noise levels, whereas CNN-based models exhibited much more severe and rapid performance degradation. These findings indicate that when evaluating deep learning models for MRI-based computer-aided diagnosis, a model's robustness to noise must be considered alongside its accuracy on noise-free data.
	
	This enhanced robustness may be linked to the capabilities of advanced architectural mechanisms. Unlike the fixed, local convolutional kernels of ResNet50 and DenseNet161, whose receptive field grows only gradually with depth, the shifted-window self-attention in Swin-T aggregates information dynamically across larger spatial neighborhoods from the early layers, which can down-weight corrupted regions rather than propagating noise directly into every subsequent feature map \cite{ref7}. Although MambaOut-Tiny replaces the recurrent state-space token mixer with simpler gated convolutions \cite{ref9}, it nevertheless retains the same hierarchical, normalized, gated macro-architecture as Swin-T; recent evidence indicates that this general architecture, rather than any specific token-mixing operation, is a key driver of model performance \cite{ref24}, which may explain why MambaOut-Tiny degrades far more gracefully than the plain residual and dense blocks of ResNet50 and DenseNet161 despite not relying on self-attention. This interpretation is also consistent with evidence from general-purpose, non-medical image classification studies, where Transformer-based architectures of comparable capacity have been shown to equal or exceed the robustness of CNNs under common corruptions such as Gaussian noise \cite{ref22,ref23}, suggesting that the robustness advantage observed in the present study is not specific to brain MRI or the BDNeuro-MRI dataset. However, this does not imply that these models consistently outperform CNNs under all conditions.

	\section{Conclusion and Future Work}
	In this study, we conducted a systematic comparative analysis of four deep learning architectures—ResNet50, DenseNet161, Swin Transformer-Tiny (Swin-T), and MambaOut-Tiny—for MRI image classification under both noise-free and noisy conditions. While all four architectures demonstrated high performance on noise-free MRI images, robustness tests using synthetic Gaussian and Rician noise revealed significant differences in model behavior under image degradation. Specifically, Swin-T and MambaOut-Tiny retained a greater portion of their performance at low and moderate noise levels, whereas ResNet50 and DenseNet161 experienced much steeper performance declines. These results indicate that high accuracy in noise-free testing is not a sufficient criterion for model robustness in the presence of noisy imaging.
	
	Overall, this study underscores the importance of assessing model robustness when evaluating deep learning-based computer-aided detection (CAD) systems. Future studies will extend model evaluation to include real-world MRI artifacts encountered in clinical settings---such as motion-induced degradation and intensity inhomogeneity---as well as larger, multi-center datasets, and will include controlled ablations that isolate the individual contributions of self-attention, gating, and hierarchical design to the robustness differences reported here. Furthermore, several strategies can be investigated to improve the noise robustness of lightweight CNN backbones such as ResNet50 without sacrificing their computational efficiency. These include noise-aware data augmentation during training (e.g., injecting Gaussian and Rician noise at randomized levels), corruption-mixing strategies such as AugMix\cite{ref25}, adversarial training based on robust optimization\cite{ref26}, and self-supervised pre-training. In addition, architectural modifications that enlarge the effective receptive field or add attention or gating blocks to CNNs may help narrow the robustness gap observed in this study.

	\section*{Acknowledgment}
	ChatGPT (OpenAI; GPT-6) was used to assist with improving the readability and linguistic clarity of the manuscript and translating text during manuscript preparation. Elicit was used to support the identification of relevant scientific literature. Sources identified with the assistance of Elicit were independently reviewed by the authors for relevance and accuracy. The authors take full responsibility for the final content, interpretations, wording, references, and scientific integrity of the manuscript and its accompanying materials.

\end{document}